\documentclass[letterpaper,journal]{IEEEtran}
\usepackage{amsmath,amssymb,booktabs,tabularx}
\usepackage{graphicx,stfloats,flushend}
\usepackage{cite}
\usepackage{url}
\usepackage{algorithm,algpseudocode}
\usepackage{xcolor}
\usepackage{fancyvrb,tcolorbox}
\definecolor{ReferenceBlue}{RGB}{0,80,220}
\usepackage[colorlinks=true,linkcolor=ReferenceBlue,citecolor=ReferenceBlue,urlcolor=ReferenceBlue]{hyperref}
\usepackage[all]{hypcap}
\graphicspath{{figures/}}

\newtheorem{proposition}{Proposition}

\begin{document}
\raggedbottom
\setlength{\dbltextfloatsep}{10pt plus 2pt minus 2pt}
\setlength{\textfloatsep}{10pt plus 2pt minus 2pt}

\title{Training-Free Channel Denoising for Semantic Communication via Orthogonal Precoding}
\author{Zhiyuan~Xi,
        Kun~Zhu,~\IEEEmembership{Member,~IEEE,}
        and~Yuanyuan~Xu,~\IEEEmembership{Member,~IEEE}%
\thanks{Z.Y. Xi and K. Zhu are with the College of Computer Science and Technology, Nanjing University of Aeronautics and Astronautics, Nanjing 210016, China (e-mail: \{xizhiyuan, zhukun\}@nuaa.edu.cn). The authors are also with Collaborative Innovation Center of Novel Software Technology and Industrialization.}%
\thanks{Y.Y. Xu is with the College of Computer and Information, Hohai University, Nanjing 211100, China (e-mail: \texttt{yuanyuan\_xu@hhu.edu.cn}).}%
}
\maketitle

\begin{figure*}[!b]
\centering
\includegraphics[width=\textwidth]{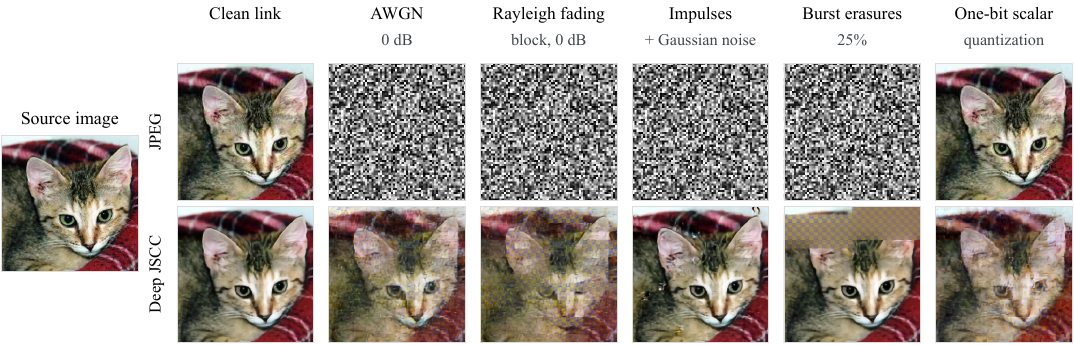}
\caption{JPEG (top) uses binary phase-shift keying with erased bits set to zero. Swin-based DeepJSCC (bottom) was trained on 13~dB AWGN. AWGN and fading use 0~dB. Both rows share the fading gains and the erasure pattern. Static marks JPEG decoding failures.}
\label{fig:intro-channels}
\end{figure*}

\begin{abstract}
Semantic communication transmits task-relevant representations for image reconstruction, yet wireless impairments, including noise, fading, and burst erasures, as well as low-precision quantization, substantially degrade reconstruction quality. While existing studies leverage diffusion models to denoise received semantic representations, most rely on multistep denoising tailored to additive Gaussian noise, limiting their generalization to burst erasures and quantization. To address these limitations, we propose a simple yet effective approach based on randomized Hadamard precoding. Applying this orthogonal transform at the transmitter and its inverse at the receiver spreads each symbol error across the components of its transform block. Under fading, burst erasures, and quantization, this redistribution brings the measured component-wise error distribution closer to the Gaussian distribution assumed in diffusion training. The receiver then uses the estimated residual noise level to select the corresponding starting step on the diffusion schedule. Consequently, reconstruction quality improves without retraining the denoiser or the codec, even for a codec trained in the absence of simulated channel noise. In experiments at equal transmit power and rate (0~dB SNR), our method outperforms the default diffusion baseline in mean peak signal-to-noise ratio (PSNR) over both Gaussian and Rayleigh block-fading channels, using only 4 denoising steps instead of 93 (4.3\% of the baseline budget). At this four-step budget, it reduces mean Learned Perceptual Image Patch Similarity (LPIPS) by 6.1\% under Gaussian noise, 12.1\% under Rayleigh block fading, and 6.3\% under one-bit quantization. Under 25\% burst erasures, a single denoising step (1.1\% of the baseline budget) reduces LPIPS by 18.0\%.
\end{abstract}


\section{Introduction}
\label{sec:introduction}

\IEEEPARstart{S}{emantic} image communication transmits compact, task-relevant representations for image reconstruction. Learned approaches such as deep joint source--channel coding (DeepJSCC)~\cite{bourtsoulatze2019deepjscc,dai2022ntscc,yang2025swinjscc} jointly train the encoder and decoder over noisy channels, enabling direct reconstruction from corrupted symbols. Fig.~\ref{fig:intro-channels} compares JPEG and DeepJSCC without separate error-correcting codes or retransmissions. JPEG fails to decode under several of the illustrated impairments. DeepJSCC maintains recognizable reconstructions across the conditions shown, including additive white Gaussian noise (AWGN) at a signal-to-noise ratio (SNR) of 0~dB.

Despite this robustness, DeepJSCC still loses substantial visual detail under several of the impairments in Fig.~\ref{fig:intro-channels}. Under Rayleigh block fading at 0~dB SNR, fine structures become difficult to distinguish. Impulsive interference on a Gaussian background leaves conspicuous speckles. Under 25\% burst erasures, a band of the image is obscured. One-bit scalar quantization degrades edges and textures across the reconstruction.

To restore these lost details, recent studies have integrated diffusion models into semantic receivers. The channel denoising diffusion model (CDDM)~\cite{wu2024cddm} denoises equalized symbols before image decoding, and DM-MIMO~\cite{duan2024dmmimo} adapts the denoising steps to the effective noise power of each spatial subchannel. DiffCom~\cite{wang2025diffcom} uses the received signal to guide generative image sampling.

These denoisers are typically trained to remove additive Gaussian perturbations, which aligns naturally with Gaussian channel noise. Burst erasures and low-precision quantization introduce structured, signal-dependent errors that limit the direct reuse of a Gaussian-trained denoiser. Moreover, iterative denoising incurs computational overhead at the receiver, as each step requires a network evaluation. \textit{Could we reshape the errors from diverse impairments so that they appear approximately Gaussian in each component of the received representation, allowing the same pretrained denoiser to operate in only a few steps?}

\begin{figure*}[!t]
\centering
\includegraphics[width=\textwidth]{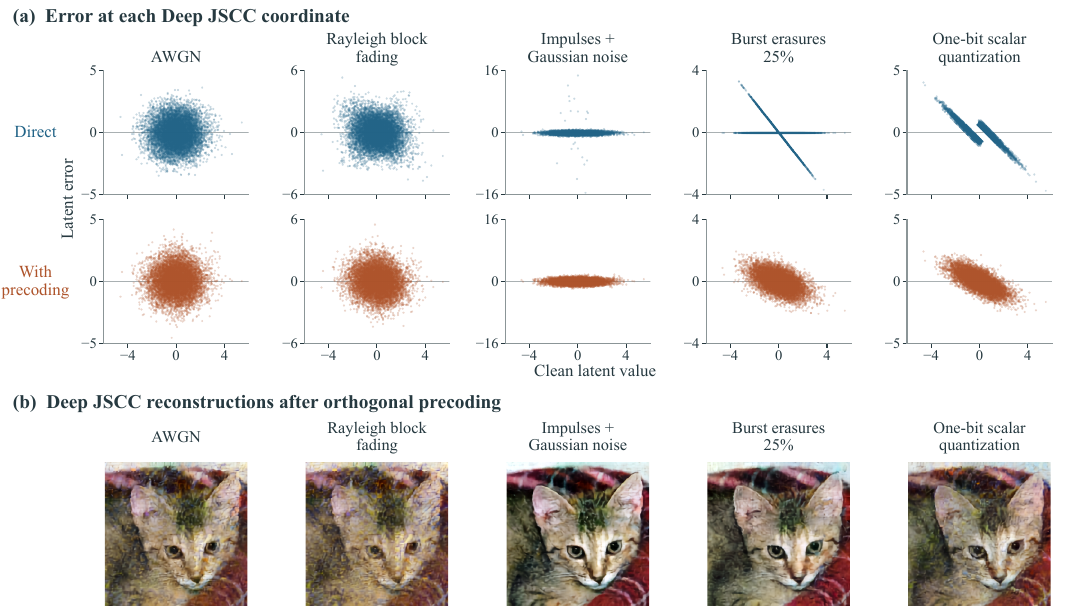}
\caption{Error redistribution in the Deep JSCC representation from Fig.~\ref{fig:intro-channels}. (a) Each point pairs a clean coordinate with its error before equalization. Direct and precoded transmission use the same channel realizations as Fig.~\ref{fig:intro-channels} and share axis limits within each column. (b) The frozen DeepJSCC decoder reconstructs the image after inverse precoding. Both panels use a full-frame randomized Hadamard transform for precoding.}
\label{fig:error-geometry}
\end{figure*}

To answer this question, we visualize how noise and other impairments affect the semantic representation. The top row of Fig.~\ref{fig:error-geometry}(a) plots each symbol's error against its clean value under direct transmission. AWGN produces a cloud centered on zero, and one-bit quantization yields two sloping bands. Under burst erasures, surviving symbols lie on the horizontal line at zero. Erased symbols lie on a downward diagonal because replacing a missing value with zero gives an error equal to the negative of the original value. In direct transmission, losing a symbol removes the observation of its corresponding latent component. If every transmitted symbol carried a balanced mixture of components, those components would share the error when a symbol was lost.

We realize this idea via randomized Hadamard precoding: the transmitter applies the transform to the semantic representation, and the receiver applies its inverse after channel correction. Because the inverse transform distributes a symbol error across its transform block with equal magnitude, multiple symbol errors combine at each recovered component as a signed sum. When many independent errors of comparable variance contribute, such sums approach a Gaussian distribution. Under the same channel realizations, the structured lines caused by burst erasures and quantization disperse into diffuse clouds in the second row of Fig.~\ref{fig:error-geometry}(a). Even with the original DeepJSCC decoder alone, the same burst erasures as in Fig.~\ref{fig:intro-channels} yields a weaker missing-band artifact and more diffuse distortion in Fig.~\ref{fig:error-geometry}(b). Since these redistributed errors in the semantic representation more closely resemble the Gaussian perturbations that diffusion denoisers are trained to remove, the receiver can estimate the residual noise level and initialize a frozen diffusion or flow-matching denoiser at the corresponding point on its schedule. After one or a few denoising steps, the receiver can further enforce consistency with surviving symbols or quantization intervals, thereby improving reconstruction without retraining either the denoiser or the semantic codec.

The contributions of this paper are summarized as follows:
\begin{itemize}
\item \textbf{Randomized Hadamard precoding and error redistribution.} We introduce a training-free, energy-preserving precoder based on the randomized Hadamard transform with $O(N\log N)$ arithmetic complexity. Its inverse spreads a localized symbol error across the corresponding latent block with equal magnitude. For independent symbol errors with finite third absolute moments, we derive a Berry--Esseen bound on the deviation of each standardized component error from a Gaussian. We measure improved Gaussian fit under block fading, burst erasures, and low-precision quantization.
\item \textbf{Training-free, few-step generative decoding with consistency projection.} We adapt frozen diffusion and flow-matching models to semantic image transmission at fixed transmit power and symbol count. The receiver matches the starting time on the training schedule to the estimated residual noise level. After one or a few denoising steps, a single Euclidean projection enforces consistency with surviving symbols or quantization intervals when available.
\item \textbf{Evaluation across codecs and non-Gaussian impairments.} We evaluate a channel-trained DeepJSCC/CDDM system and an image autoencoder trained without simulated channel noise, paired with frozen DiT and SiT priors. At equal transmit power and rate, under 25\% burst erasures, precoding alone raises mean peak signal-to-noise ratio (PSNR) by 0.75~dB without diffusion. Under the same impairment, the complete method uses one denoising step (1.1\% of the 93-step baseline budget) and reduces mean Learned Perceptual Image Patch Similarity (LPIPS) by 18.0\% relative to default CDDM (Table~\ref{tab:cddm-main}). With the same one-step DiT denoiser and consistency rule, adding precoding raises mean PSNR by 3.70~dB under 25\% burst erasures and by 3.89~dB under one-bit quantization (Table~\ref{tab:receivers}).
\end{itemize}

The remainder of this paper is organized as follows. Section~\ref{sec:related-work} reviews related work. Sections~\ref{sec:system} and~\ref{sec:method} present the system model and the proposed method, respectively. Section~\ref{sec:experiments} reports the experimental results, and Section~\ref{sec:conclusion} concludes the paper.

\section{Related Work}
\label{sec:related-work}

This section reviews learned coding for semantic image communication and diffusion-based methods for recovering from channel impairments. Table~\ref{tab:related} compares how image semantic communication methods recover from transmission errors and which impairments each study evaluates.

\subsection{Semantic communication for image transmission}
DeepSC encodes sentence semantics for transmission and reconstructs text at the receiver~\cite{xie2021deepsc}. For image transmission, DeepJSCC learns a direct mapping from pixels to channel symbols~\cite{bourtsoulatze2019deepjscc}. NTSCC uses an entropy model to allocate channel uses according to image content~\cite{dai2022ntscc}, and SwinJSCC adapts its representation to the channel SNR and target rate~\cite{yang2025swinjscc}.

How an encoder distributes information across packets affects what the receiver can recover after a packet loss. LGSemCom interleaves the bits of its semantic representation across packets, replaces missing bits with a learned token, and trains a generative image decoder under erasures~\cite{bo2026lgsemcom}. GRACE trains a neural video codec under simulated packet loss to make partially received frames decodable~\cite{cheng2024grace}. Generative feature imputing (GFI) concentrates packet errors spatially, uses diffusion to fill missing entries in the semantic representation, and allocates power by packet importance~\cite{huang2026imputation}. In our method, inverse precoding spreads the error from each lost symbol across the semantic coordinates, and the receiver restores the observed coefficients after denoising.

DDNM enforces consistency with linear measurements during reverse diffusion~\cite{wang2023ddnm}. In our setting, the surviving rows of the precoder define partial orthogonal measurements under erasures. Here the transmission basis and residual-scale calibration also accommodate fading, impulses, and quantization, with one final projection when exact symbol constraints are available.

\begin{table*}[!t]
\caption{Error recovery methods and impairments evaluated in image semantic communication}
\label{tab:related}
\centering
\footnotesize
\setlength{\tabcolsep}{3pt}
\renewcommand{\arraystretch}{1.15}
\newcommand{\tested}{$\checkmark$}
\begin{tabularx}{\textwidth}{@{}l>{\raggedright\arraybackslash}X*{5}{c}@{}}
\toprule
& & \multicolumn{5}{c}{Channel or impairment evaluated} \\
\cmidrule(l){3-7}
Method & Receiver operation & AWGN & Fading & \shortstack{Impulsive\\noise} & Erasures & \shortstack{Low-precision\\quantization} \\
\midrule
CDDM~\cite{wu2024cddm} & Denoises equalized JSCC symbols & \tested & \tested & & & \\
DM-MIMO~\cite{duan2024dmmimo} & Jointly denoises spatial subchannels & & \tested & & & \\
SGD-JSCC~\cite{zhang2026sgd} & Guides denoising with semantic cues & \tested & \tested & & & \\
HiFi-DiffCom~\cite{wang2025diffcom} & Guides image sampling with the received signal & \tested & \tested & & & \\
TF-DJSCC~\cite{tang2025trainingfree} & Matches sampling to latent noise & \tested & & & & \\
OSD-JSCC~\cite{tang2026osd} & Refines a decoded latent in one step & \tested & & & & \\
LGSemCom~\cite{bo2026lgsemcom} & Decodes surviving semantic bits & & & & \tested & \\
GFI~\cite{huang2026imputation} & Imputes missing semantic features & \tested & \tested & & \tested & \\
\midrule
\textbf{Ours} & Applies inverse precoding and one-step denoising & \tested & \tested & \tested & \tested & \tested \\
\bottomrule
\end{tabularx}
\par\smallskip
\parbox{\textwidth}{\footnotesize
A check marks a reported test. AWGN denotes a nonfading Gaussian link. Fading includes Rayleigh channels (MIMO for DM-MIMO) and the multipath channel of HiFi-DiffCom. Low-precision quantization denotes a test of quantization distortion. LGSemCom tests random erasures, and GFI treats decoding failures as erasures.}
\end{table*}

\subsection{Diffusion models for channel denoising}
Some receivers estimate the transmitted symbols from noisy observations and pass those estimates to the image decoder. CDDM learns a prior over the symbols produced by a JSCC encoder and initializes reverse diffusion from the equalized signal~\cite{wu2024cddm}. In a multiple-input multiple-output (MIMO) link, different spatial subchannels can have different effective noise powers. DM-MIMO uses singular value decomposition (SVD) and assigns sampling steps by subchannel~\cite{duan2024dmmimo}. DDNM-MIMO incorporates the precoder, channel, and equalizer into a diffusion null-space sampler~\cite{tao2026ddnm}. SGD-JSCC uses semantic cues and an SNR-matched starting level~\cite{zhang2026sgd}. Xu \emph{et al.} use diffusion posterior sampling to jointly equalize and denoise the received semantic representation~\cite{xu2025speds}. Nguyen \emph{et al.} condition their denoiser on channel state information~\cite{nguyen2026addm}.

Pei \emph{et al.} use consistency distillation to denoise received semantic representations in fewer steps~\cite{pei2025latent}. Du and Yang train a channel-adaptive diffusion model for one-step denoising~\cite{du2026onestep}.

On a digital link, discrete diffusion can correct errors in received indices. Tang \emph{et al.} apply it to a vector-quantized codec~\cite{tang2026discrete}, Huh \emph{et al.} model symbol transitions with a continuous-time Markov chain~\cite{huh2026markov}, and DGSemCom conditions discrete posterior sampling on corrupted product-quantized codes~\cite{liang2026dgsemcom}. In our quantization experiment the index arrives correctly. It identifies an interval of possible transmitted values, which the receiver enforces after denoising.

\subsection{Generative image reconstruction from channel observations}
An image prior can also infer details directly from evidence about the scene. Yilmaz \emph{et al.} transmit a lower-resolution observation and use diffusion to recover detail in its null space~\cite{yilmaz2024perceptual}. DiffJSCC conditions a pretrained generator on spatial and textual cues derived from the received signal~\cite{yang2025diffjscc}. DiT-JSCC jointly learns an encoder with separate branches for semantics and detail and a conditional diffusion transformer for image reconstruction~\cite{tan2026ditjscc}.

SING models the degradation of a DeepJSCC reconstruction using a linear approximation or an invertible network, then uses diffusion to recover image detail~\cite{chen2026sing}. DiffCom keeps an image prior fixed and enforces agreement between candidate images and the received signal during posterior sampling. Its blind variant also estimates the channel response~\cite{wang2025diffcom}. Tang \emph{et al.} use a pretrained diffusion model at both ends of the link. The transmitter sends a partially inverted latent, and the receiver continues inversion and runs noise-adjusted sampling~\cite{tang2025trainingfree}.

OSD-JSCC uses a learned JSCC decoder to predict a noisy image latent and semantic tokens. It refines the latent at an SNR-dependent time with a pretrained diffusion model adapted through low-rank updates~\cite{tang2026osd}. Land-then-Transport (LTT) trains a flow decoder on a Gaussian smoothing path and uses the effective noise variance to select the starting time. It reuses the trained decoder across AWGN, Rayleigh fading, and MIMO links~\cite{fu2026ltt}.

Our fixed precoder operates directly on the semantic encoder output. The receiver initializes a frozen denoiser at the estimated residual noise level and applies the received symbol constraints after denoising.

\section{System Model}
\label{sec:system}
In a point-to-point semantic image link, a frozen encoder $E$ maps the source image $x$ to $z=E(x)\in\mathbb R^N$, and a frozen decoder reconstructs $\hat x=E_{\rm dec}(z_{\rm out})$. The codec incorporates any scaling needed to work in the prior's latent units. A frame has $N$ real coordinates, or $N/2$ complex slots. We express all powers per real coordinate in the units of $z$. The receiver uses $P=\mathbb E\|z\|_2^2/N$ from disjoint calibration data or the per-frame power derived from the known normalization. Table~\ref{tab:notation} summarizes the notation.

\begin{table}[!ht]
\caption{Principal notation}
\label{tab:notation}
\centering
\footnotesize
\setlength{\tabcolsep}{3pt}
\renewcommand{\arraystretch}{1.04}
\begin{tabularx}{\columnwidth}{@{}l>{\raggedright\arraybackslash}X@{}}
\toprule
Symbol & Meaning \\
\midrule
$x,\,\hat x$ & Source and reconstructed images \\
$E,\,E_{\rm dec}$ & Frozen encoder and decoder \\
$z,\,\hat z,\,z_{\rm out}$ & Clean, denoised, and final latents \\
$N,\,N_{\rm H}$ & Real coordinates per frame and per transform block \\
$H,\,D,\,U$ & Hadamard and sign matrices per block, and full-frame precoder \\
$s,\,y,\,\bar y$ & Sent symbols, raw observation, and corrected symbols \\
$v,\,e,\,\delta$ & Denoiser observation, symbol error, and latent residual \\
$P,\,\nu,\,\hat\sigma$ & Signal power, noise power, and residual RMS estimate \\
$h_k,\,w_k,\,\lambda_k,\,\bar\lambda$ & Fading gain, weight, equalized gain, and its mean \\
$m_k,\,q$ & Retention indicator and retained fraction \\
$Q_k,\,I_k$ & Scalar quantizer and interval specified by its index \\
$t,\,j,\,d_j$ & Flow time, diffusion index, and noise-to-signal amplitude ratio \\
$K,\,L$ & Denoiser budget and actual evaluation count \\
$\mathcal C(y)$ & Set of symbol vectors consistent with exact observations \\
\bottomrule
\end{tabularx}
\end{table}

\subsection{Orthogonal precoding and transmit energy}
The transmitter sends $s=Uz$, with $U=I_N$ for direct transmission. A precoding block uses $HD$, where $H$ is a normalized Hadamard matrix of order $N_{\rm H}$ and $D$ contains independent equiprobable signs on its diagonal, generated from a shared seed. DiT and SiT use a single Sylvester block ($U=HD$, $N_{\rm H}=N$) before packing adjacent real pairs. CDDM applies the same Kronecker block separately to the real and imaginary parts. Stacking these parts gives $U=\operatorname{diag}(HD,HD)$ with $N_{\rm H}=N/2$. Let $\mathcal B(i)$ denote the indices in the block of coordinate $i$. The block inverse is $DH^\top$, so $U^\top U=I_N$. Precoding preserves frame energy, $\|s\|_2^2=\|z\|_2^2$, and the number of channel symbols.

\subsection{Channel and impairment models}
\emph{AWGN and impulsive interference.} For AWGN, $y_k=s_k+n_k$, where the white Gaussian noise $n_k\sim\mathcal N(0,\nu)$ is independent of $s$. The impulsive link adds $B_kA_k$, with $B_k\sim\operatorname{Bernoulli}(p)$ and centered amplitude $A_k$ of variance $\tau^2$. Gaussian noise, activations, and amplitudes are mutually independent. The impulse-only case uses $\nu=0$.

\emph{Coherent Rayleigh block fading.} After phase compensation, $y_k=h_k s_k+n_k$. The receiver knows the nonnegative gain $h_k$, which is constant within each fading block.

\emph{Burst erasures.} With zero filling, $y_k=m_k s_k$ with a known mask ($m_k=1$ for retained symbols). A burst erases a contiguous segment of the transmitted frame.

\emph{Low-precision scalar quantization.} The error-free index specifies the bin $I_k$ containing $s_k$ and the reconstruction level $y_k=Q_k(s_k)$.

\subsection{Receiver processing and recovery objective}
The receiver uses $y$, link state, and calibration data to compute $\bar y$ and estimate the residual RMS $\hat\sigma$.

\begin{samepage}
For $e=\bar y-s$, inverse precoding gives
\begin{equation}
 v=U^\top\bar y=U^\top(s+e)=z+\delta,\qquad
 \delta=U^\top e .
 \label{eq:effective}
\end{equation}
\end{samepage}
The receiver computes $v$ using only $\bar y$ and $U$. It obtains the estimate $\hat z$ in $L\le K$ evaluations of a frozen diffusion or flow-matching prior, with the starting point set by $\hat\sigma$. With noiseless retained values or error-free quantizer indices, it enforces the exact constraints $\mathcal C(y)$ after denoising. The resulting $z_{\rm out}$ is passed to the image decoder. Section~\ref{sec:method} details the receiver operations.

\begin{figure*}[!t]
\centering
\includegraphics[width=\textwidth]{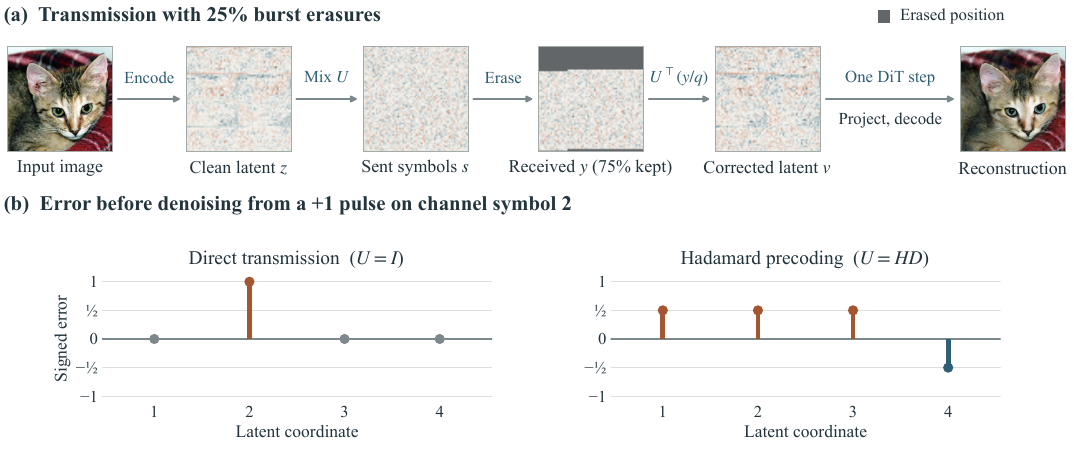}
\caption{(a) The maps show real coordinates in row-major order on a common, zero-centered scale. Gray marks the erased positions. The receiver divides the zero-filled $y$ by the retained fraction $q$, applies $U^\top$, takes one DiT step, and restores the observed symbols before decoding. (b) A unit pulse affects one latent coordinate under direct transmission and four coordinates of magnitude $1/2$ under Hadamard precoding. Both cases have unit total squared error.}
\label{fig:method}
\end{figure*}
\begin{samepage}
\section{Orthogonal Precoding and Generative Decoding}
\label{sec:method}
The receiver corrects the signal gain and estimates the residual power in the symbol domain. Inverse precoding then redistributes the residual in the latent domain. Its estimated scale selects the starting point of the frozen prior, and a final projection uses exact symbol constraints when available. Fig.~\ref{fig:method} shows these operations for burst erasures.\par
\end{samepage}

\subsection{Channel correction and residual power}
\label{sec:additive-residual}
Table~\ref{tab:calibration} gives the corrections and the corresponding residual power estimates. For fading, the scalar linear MMSE weight is $w_k=h_k/(h_k^2+\nu/P)$. Let $\lambda_k=w_kh_k$ and $\bar\lambda=N^{-1}\sum_k\lambda_k>0$. The receiver divides the equalized observation by $\bar\lambda$ to correct its mean gain across the frame. For erasures it divides the zero-filled observation by the retained fraction $q=N^{-1}\sum_k m_k>0$. These corrections give
\begin{equation}
 e_k=\begin{cases}
 n_k+B_kA_k, & \text{additive noise},\\
 (\lambda_k/\bar\lambda-1)s_k+w_kn_k/\bar\lambda,
     & \text{fading},\\
 (m_k/q-1)s_k, & \text{erasures},\\
 \mu_s+(y_k-\mu_y)/g-s_k, & \text{quantization}.
 \end{cases}
 \label{eq:channel-residuals}
\end{equation}
For a quantizer group, use $S$ for a calibrated input sample and $Q$ for that group's quantizer. The offsets are $\mu_s=\mathbb E_{\rm cal}[S]$ and $\mu_y=\mathbb E_{\rm cal}[Q(S)]$, and $g=\operatorname{Cov}_{\rm cal}(S,Q(S))/\operatorname{Var}_{\rm cal}(S)>0$. The calibration residual is $\mu_s+(Q(S)-\mu_y)/g-S$. Its mean is zero under the calibration law. The estimated power pools squared residuals across the applicable groups. The native-latent ablations use four groups in transmission order, and the fixed-rate CDDM and image-prior comparisons use a single group.

\begin{proposition}[Power under random signs]
Averaging over signs, each transmitted coordinate has the mean power of its transform block. For a link state independent of the source and signs, the frame-averaged residual power is $P(1-\bar\lambda)/\bar\lambda$ for fading and $P(1-q)/q$ for noiseless erasures. Both expressions hold for blocks of equal mean power $P$ or for the two CDDM blocks with shared gains or mask and frame-average power $P$. The additive model gives $\nu+p\tau^2$.
\end{proposition}

\begin{IEEEproof}
The signs are independent of the latent. At fixed $z$, independence and zero mean of the signs eliminate the cross terms in $s_k^2$. Every squared Hadamard entry within the block equals $1/N_{\rm H}$, so $\mathbb E_D[s_k^2\mid z]=N_{\rm H}^{-1}\sum_{i\in\mathcal B(k)}z_i^2$.

Orthogonality gives $\|\delta\|_2^2=\|e\|_2^2$. Under fading the noise is centered and independent of the transmitted symbols. With per-coordinate signal power $P$, the terms in the mean squared symbol error satisfy
\begin{align}
 \mathbb E[e_k^2\mid h]
 &=P(\lambda_k/\bar\lambda-1)^2
   +\nu w_k^2/\bar\lambda^2 \nonumber\\
 &=P\bigl(1-2\lambda_k/\bar\lambda+\lambda_k/\bar\lambda^2\bigr),
 \label{eq:fading-power}
\end{align}
where $w_k^2(h_k^2P+\nu)=P\lambda_k$. Taking the mean over $k$ gives $P(1-\bar\lambda)/\bar\lambda$. Likewise, $m_k^2=m_k$ gives $N^{-1}\sum_k(m_k/q-1)^2=1/q-1$. In the two-block case with shared channel coefficients, pairing the two real components of each slot replaces their two powers by their average in these sums. This yields the same formulas with the frame-average $P$. For additive disturbances, the centered independent terms have powers $\nu$ and $p\tau^2$.
\end{IEEEproof}
The receiver uses these average powers and the calibrated quantization power as estimates $\hat\sigma^2$.

\begin{table*}[!t]
\caption{Receiver corrections and estimates of mean latent residual power}
\label{tab:calibration}
\centering\footnotesize
\begin{tabularx}{\textwidth}{@{} l l l >{\raggedright\arraybackslash}X @{}}
\toprule
Observation & Corrected symbol $\bar y_k$ & Residual power $\hat\sigma^2$ & Information used at the receiver \\
\midrule
AWGN & $y_k$ & $\nu$ & Background noise power \\
Sparse impulses & $y_k$ & $\nu+p\tau^2$ & Background noise power, pulse probability and amplitude variance \\
Rayleigh block fading & $w_k y_k/\bar\lambda$ & $P(1-\bar\lambda)/\bar\lambda$ & Channel gains, background noise power and signal power \\
Burst erasures ($q>0$) & $y_k/q$ & $P(1-q)/q$ & Retained values, their positions and signal power \\
Scalar quantization & $\mu_s+(y_k-\mu_y)/g$ & Calibrated mean squared residual & Received index, codebook and calibration statistics \\
\bottomrule
\end{tabularx}
\end{table*}

\subsection{Error redistribution and marginal Gaussianity}
For the same symbol error vector $e$, direct transmission places each error in its corresponding latent coordinate. With precoding, write $U_{ki}=c_{ki}/\sqrt{N_{\rm H}}$ for $k\in\mathcal B(i)$ with $c_{ki}\in\{-1,1\}$, and set $U_{ki}=0$ elsewhere. Equation~\eqref{eq:effective} gives
\begin{equation}
 \delta_i=\frac{1}{\sqrt{N_{\rm H}}}\sum_{k\in\mathcal B(i)}c_{ki} e_k,
 \qquad \|\delta\|_2^2=\|e\|_2^2 .
 \label{eq:pulse}
\end{equation}
An error $e_k$ acting alone contributes $|e_k|/\sqrt{N_{\rm H}}$ in magnitude to every coordinate in its block (Fig.~\ref{fig:method}(b)). Under fading, erasures, or quantization, changing the transmitted symbols can also change $e$ itself.

\begin{proposition}[Gaussian approximation of a coordinate]
Fix $U$ and the link state. Suppose the errors in the transform block of coordinate $i$ are independent, with $\xi_k=e_k-\mathbb E[e_k]$, positive total variance $V_i=\sum_{k\in\mathcal B(i)}\mathbb E[\xi_k^2]$, and finite third absolute moments. If $T_i$ is $\delta_i$ centered and standardized under this law, then
\begin{equation}
 \sup_{r\in\mathbb R}|\Pr(T_i\le r)-\Phi(r)|
 \le C_{\rm BE}\,
 \frac{\sum_{k\in\mathcal B(i)}\mathbb E|\xi_k|^3}{V_i^{3/2}},
 \label{eq:be}
\end{equation}
where $\Phi$ is the standard normal CDF and $C_{\rm BE}$ is universal.
\end{proposition}

\begin{IEEEproof}
By~\eqref{eq:pulse}, the variance of $\delta_i$ is $V_i/N_{\rm H}$. Its standardized form is $T_i=V_i^{-1/2}\sum_{k\in\mathcal B(i)}c_{ki}\xi_k$. The signs preserve independence, variance, and third absolute moments. Applying the Berry--Esseen inequality to this sum yields~\eqref{eq:be}~\cite{berry1941accuracy,esseen1945fourier}.
\end{IEEEproof}
For i.i.d. pulses with $\nu=0$, the bound in~\eqref{eq:be} is $C_{\rm BE}\rho_3/(\tau^3\sqrt{N_{\rm H}p})$, where $\rho_3=\mathbb E|A_k|^3$. Orthogonality preserves the joint law of AWGN. Under fading, erasures, or quantization, errors can remain signal-dependent. At fixed $U$ their covariance becomes $U^\top\operatorname{Cov}(e)U$, which can have off-diagonal entries.

\par
\begin{tcolorbox}[title={Adding precoding to CDDM},fonttitle=\normalfont\small\bfseries,
  colback=white,colbacktitle=white,coltitle=black,colframe=black!75,
  sharp corners,boxrule=0.45pt,titlerule=0.4pt,boxsep=0pt,
  left=5pt,right=5pt,top=4pt,bottom=4pt,toptitle=3pt,bottomtitle=3pt,
  before skip=5pt,after skip=8pt]
\begin{Verbatim}[fontsize=\small,commandchars=\\\{\}]
\textcolor{ReferenceBlue}{+ U = SignedHadamard(device)  # shared seed}
  s, scale = pack(encoder(x)[0])
\textcolor{ReferenceBlue}{+ s = U(s)                    # transmitter}
  y = channel(s)
\textcolor{ReferenceBlue}{+ y = U(y, inverse=True)      # receiver}
  z_hat = sampler(y / norm, snr, train_snr,
                  ones_like(y.real), "awgn")
  x_hat = decoder(z_hat * scale)
\end{Verbatim}
\end{tcolorbox}
\noindent The three blue lines marked \(+\) add precoding to the CDDM inference code~\cite{wu2024cddm}. The transmitter and receiver generate the same $U$ from a shared seed and reuse it across frames. Here \texttt{pack} normalizes and packs the encoder output into complex symbols, and \texttt{norm} sets the sampler's input scale.

\subsection{Noise matching and the denoising budget}
For $\hat\sigma>0$, the receiver matches the amplitude of the residual in $v$ to the training path. An independent white Gaussian residual of the matched scale gives the exact training law. For structured residuals, the receiver uses the same amplitude match. Let $K\geq1$ be the requested number of denoiser evaluations. At $\hat\sigma=0$ the receiver sets $\hat z=v$ and $L=0$.

\emph{Linear flow matching.} Let $Z$ be a clean random training latent and $\epsilon\sim\mathcal N(0,I_N)$ independent of $Z$. The SiT path is $Z_t^{\rm F}=tZ+(1-t)\epsilon$, with clean data at $t=1$~\cite{ma2024sit}. The initial state and time are
\begin{equation}
 t_0=(1+\hat\sigma)^{-1},\qquad X_0=t_0 v .
 \label{eq:fm}
\end{equation}
The ratio of the noise and signal coefficients on the path is $(1-t_0)/t_0=\hat\sigma$. With $L=K$ and $\Delta t=(1-t_0)/L$, the Euler update is
\begin{equation}
 t_\ell=t_0+\ell\Delta t,\qquad
 X_{\ell+1}=X_\ell+\Delta t\,u_\theta(X_\ell,t_\ell),
 \label{eq:euler-sweep}
\end{equation}
for $0\le\ell<L$, giving $t_L=1$ and $\hat z=X_L$.

\begin{proposition}[One-step flow risk under the training law]
At time $t$, let $\mu_t(\zeta)=\mathbb E[Z\mid Z_t^{\rm F}=\zeta]$,
$u^*(\zeta,t)=\mathbb E[Z-\epsilon\mid Z_t^{\rm F}=\zeta]$, and
$f_{\theta,t}(\zeta)=\zeta+(1-t)u_\theta(\zeta,t)$. For finite second moments and per-coordinate risk $\mathcal R_t(f)=N^{-1}\mathbb E\|f(Z_t^{\rm F})-Z\|_2^2$,
\begin{align}
 &\mathcal R_t(f_{\theta,t})-\mathcal R_t(\mu_t)\nonumber\\
 &\quad=\frac{(1-t)^2}{N}
 \mathbb E\bigl\|u_\theta(Z_t^{\rm F},t)-u^*(Z_t^{\rm F},t)\bigr\|_2^2.
 \label{eq:flow-risk}
\end{align}
\end{proposition}

\begin{IEEEproof}
Taking conditional expectations in $Z=Z_t^{\rm F}+(1-t)(Z-\epsilon)$ yields $\mu_t(\zeta)=\zeta+(1-t)u^*(\zeta,t)$. The one-step estimation error relative to $\mu_t$ is therefore $(1-t)(u_\theta-u^*)$. The conditional-mean residual $Z-\mu_t(Z_t^{\rm F})$ is orthogonal in expectation to $f_{\theta,t}(Z_t^{\rm F})-\mu_t(Z_t^{\rm F})$. Expanding the risk difference gives~\eqref{eq:flow-risk}.
\end{IEEEproof}
Under the matched law, an exact velocity predictor gives the MMSE estimate in one step. The factor $(1-t)^2$ quantifies how a velocity prediction error contributes to the one-step excess MSE.

\emph{Variance-preserving diffusion.} The training state is $Z_j^{\rm D}=a_j Z+b_j\epsilon$, with $a_j=\sqrt{\bar\alpha_j}$, $b_j=\sqrt{1-\bar\alpha_j}$, and $d_j=b_j/a_j$. With DiT, we select the nearest positive ratio on a logarithmic scale,
\begin{equation}
 j_0=\arg\min_{j:\,d_j>0}|\log d_j-\log\hat\sigma|,
 \qquad X_0=a_{j_0}v .
 \label{eq:dit}
\end{equation}
The CDDM implementation uses its native SNR table and input normalization as detailed in Section~\ref{sec:cddm}. For either model, set $L=\min(K,j_0+1)$. When $L=1$, the model is evaluated at $j_0$ only. Otherwise set
\begin{equation}
 j_\ell=\operatorname{round}\!\left[\left(1-\frac{\ell}{L-1}\right)j_0\right],
 \qquad 0\le\ell<L.
 \label{eq:diff-grid}
\end{equation}
Append the clean endpoint $j_L=-1$ with $(a_{-1},b_{-1})=(1,0)$. At each selected index, predict $\hat\epsilon_\ell=\epsilon_\theta(X_\ell,j_\ell)$ and perform a deterministic DDIM update~\cite{song2021ddim},
\begin{align}
 \tilde z_\ell
 &=\bigl(X_\ell-b_{j_\ell}\hat\epsilon_\ell\bigr)/a_{j_\ell},
 \nonumber\\
 X_{\ell+1}
 &=a_{j_{\ell+1}}\tilde z_\ell+b_{j_{\ell+1}}\hat\epsilon_\ell .
 \label{eq:diff-step}
\end{align}
The last state is $\hat z=X_L$. With the DiT initialization and $K=1$, this is $\hat z=v-d_{j_0}\hat\epsilon_0$. If $X_0$ follows the exactly matched training law, an exact conditional-mean noise predictor gives $\hat z=\mathbb E[Z\mid Z_{j_0}^{\rm D}=X_0]$ by taking conditional expectations in the training path.

\emph{Sensitivity of the starting level.} For DiT, if $d_j\le\hat\sigma\le d_{j+1}$ for consecutive positive ratios in increasing order, the decision boundary is the midpoint in log space. Thus
\begin{equation}
 |\log(d_{j_0}/\hat\sigma)|\le\tfrac12\log(d_{j+1}/d_j).
 \label{eq:rounding}
\end{equation}
For a positive reference scale $\sigma$, the SiT time changes by
\begin{equation}
 |t_0(\hat\sigma)-t_0(\sigma)|
 =\frac{|\hat\sigma-\sigma|}{(1+\hat\sigma)(1+\sigma)},
 \label{eq:time-sensitivity}
\end{equation}
where $t_0(\cdot)$ denotes the mapping in~\eqref{eq:fm}. Both relations apply regardless of the subsequent denoising budget.

\subsection{Consistency with exact observations}
Let $\mathcal C(y)$ be the set of transmitted vectors that agree with retained symbols or belong to the closures of the reported quantization bins. With $\tilde s=U\hat z$, the receiver forms
\begin{equation}
 \tilde s^{\rm proj}=\Pi_{\mathcal C(y)}(\tilde s),\qquad
 z_{\rm out}=U^\top\tilde s^{\rm proj},\qquad
 \hat x=E_{\rm dec}(z_{\rm out}).
 \label{eq:projection}
\end{equation}
For noiseless retained symbols it sets $\tilde s_k^{\rm proj}=m_k y_k+(1-m_k)\tilde s_k$. For quantization it clamps $\tilde s_k$ to the closed interval $\overline{I_k}$, which may be unbounded on one side. Both projections use the raw observations, while the gain-corrected symbols initialize the denoiser. For additive noise or fading, $z_{\rm out}=\hat z$.

\begin{proposition}[Latent error after consistency projection]
When the transmitted symbols obey the receiver's exact constraints,
\begin{equation}
 \|\hat z-z\|_2^2-\|z_{\rm out}-z\|_2^2
 \ge \|\tilde s-\tilde s^{\rm proj}\|_2^2.
 \label{eq:quant-gain}
\end{equation}
For noiseless retained symbols the inequality is an equality, and its right-hand side is $\sum_{k:m_k=1}(\tilde s_k-y_k)^2$.
\end{proposition}

\begin{IEEEproof}
The set $\mathcal C(y)$ is closed and convex, and $s\in\mathcal C(y)$. The projection satisfies
$(\tilde s-\tilde s^{\rm proj})^\top(\tilde s^{\rm proj}-s)\ge0$.
Expanding $\|\tilde s-s\|_2^2$ around $\tilde s^{\rm proj}$ and using orthogonality of $U$ yields~\eqref{eq:quant-gain}. For noiseless erasures, $\tilde s^{\rm proj}-s$ vanishes on retained positions and $\tilde s-\tilde s^{\rm proj}$ vanishes on erased positions. Their inner product is zero.
\end{IEEEproof}
This guarantee is for squared error in the latent representation.

\begin{algorithm}[!t]
\caption{Noise-matched decoding with a step budget}
\label{alg:receiver}
\footnotesize
\begin{algorithmic}[1]
\Require Image $x$, codec $(E,E_{\rm dec})$, shared $U$, frozen prior and schedule, link calibration, budget $K\ge1$
\Ensure Reconstructed image $\hat x$
\Statex \textit{Transmitter}
\State $z\gets E(x)$, \quad $s\gets Uz$
\State Transmit $s$ or the quantizer indices for $s$
\Statex \textit{Receiver}
\State Compute $\bar y$ and $\hat\sigma$ by Table~\ref{tab:calibration}
\State $v\gets U^\top\bar y$, \quad $\hat z\gets v$
\If{$\hat\sigma>0$}
  \If{the prior predicts flow velocity}
    \State Set $t_0,X_0$ by~\eqref{eq:fm} and $L\gets K$
    \State Apply~\eqref{eq:euler-sweep} for $\ell=0,\ldots,L-1$
  \Else
    \State Match $j_0,X_0$ to the prior's schedule
    \State Set $L\gets\min(K,j_0+1)$ and choose the indices
    \State Apply~\eqref{eq:diff-step} for $\ell=0,\ldots,L-1$
  \EndIf
  \State $\hat z\gets X_L$
\EndIf
\State $z_{\rm out}\gets\hat z$
\If{exact retained values or quantization bins are available}
  \State $z_{\rm out}\gets U^\top\Pi_{\mathcal C(y)}(U\hat z)$
\EndIf
\State \Return $E_{\rm dec}(z_{\rm out})$
\end{algorithmic}
\end{algorithm}

\subsection{Computational cost}
Algorithm~\ref{alg:receiver} uses a forward transform at the transmitter and an inverse transform at the receiver. The final projection adds one transform in each direction, regardless of the denoising budget. A Sylvester block uses $N_{\rm H}\log_2 N_{\rm H}$ additions or subtractions, plus scaling. CDDM applies the fixed order-12 factors along separate tensor axes and uses the fast recursion for the power-of-two factor. The resulting transform cost is $O(N\log N_{\rm H})$ with $O(N)$ working memory for the frame. The frozen prior is evaluated once per scheduled update, for $L$ evaluations.

\section{Experiments}
\label{sec:experiments}
We first compare reconstruction at fixed transmit power and rate as the CDDM budget changes. We then hold the receiver fixed to isolate the effect of precoding and test whether that effect transfers to frozen diffusion and flow-matching image priors.

\subsection{Original and adapted CDDM at matched transmit power and rate}
\label{sec:cddm}

\newcommand{\CDDMBudgetHigh}{%
AWGN, 10 dB & 26.68 / 0.308 & 26.68 / 0.308 & \textbf{26.89} / \textbf{0.301} & 26.55 / 0.317 & 26.81 / 0.305 & 26.88 / \textbf{0.301} \\%
Rayleigh block fading, 10 dB & 24.57 / 0.382 & 24.80 / 0.379 & 24.83 / 0.368 & 24.50 / 0.390 & 25.00 / 0.368 & \textbf{25.23} / \textbf{0.358} \\%
Sparse impulses & 26.36 / 0.310 & 26.65 / 0.309 & 26.56 / 0.311 & 26.53 / 0.318 & 26.79 / 0.306 & \textbf{26.87} / \textbf{0.302} \\%
25\% burst erasures & 22.86 / 0.418 & 23.61 / 0.398 & 23.04 / 0.408 & \textbf{24.80} / \textbf{0.335} & 24.67 / 0.339 & 24.55 / 0.344 \\%
One-bit scalar quantization & 21.32 / 0.495 & 22.32 / 0.480 & 21.28 / 0.474 & 22.42 / 0.465 & 22.94 / 0.444 & \textbf{23.28} / \textbf{0.428} \\%
}
\newcommand{\CDDMBudgetLow}{%
AWGN, 0 dB & 19.26 / 0.558 & 19.27 / 0.559 & 20.28 / 0.542 & 20.92 / 0.542 & 21.52 / 0.509 & \textbf{21.94} / \textbf{0.483} \\%
Rayleigh block fading, 0 dB & 18.66 / 0.619 & 18.93 / 0.616 & 16.73 / 0.626 & 20.01 / 0.581 & 20.47 / 0.550 & \textbf{20.82} / \textbf{0.523} \\%
}

\begin{table*}[!t]
\caption{Default CDDM, adapted CDDM, and JSCC at equal transmit power and slot count. Entries are mean PSNR (dB, higher is better) / LPIPS (lower is better). Bold marks the best displayed value in each row for each metric, including ties.}
\label{tab:cddm-main}
\centering\footnotesize
\setlength{\tabcolsep}{2.5pt}
\begin{tabular*}{\textwidth}{@{\extracolsep{\fill}}lcccccc@{}}
\toprule
& \multicolumn{2}{c}{JSCC (0 steps)} & CDDM & \multicolumn{3}{c}{Adapted CDDM with precoding} \\
\cmidrule(lr){2-3}\cmidrule(lr){4-4}\cmidrule(l){5-7}
Condition & Direct & Orthogonal precoding & 93 steps & 1 step & 4 steps & 93 steps \\
\midrule
\CDDMBudgetHigh
\midrule
\CDDMBudgetLow
\bottomrule
\end{tabular*}
\end{table*}

\begin{figure*}[!t]
\centering
\includegraphics[width=\textwidth]{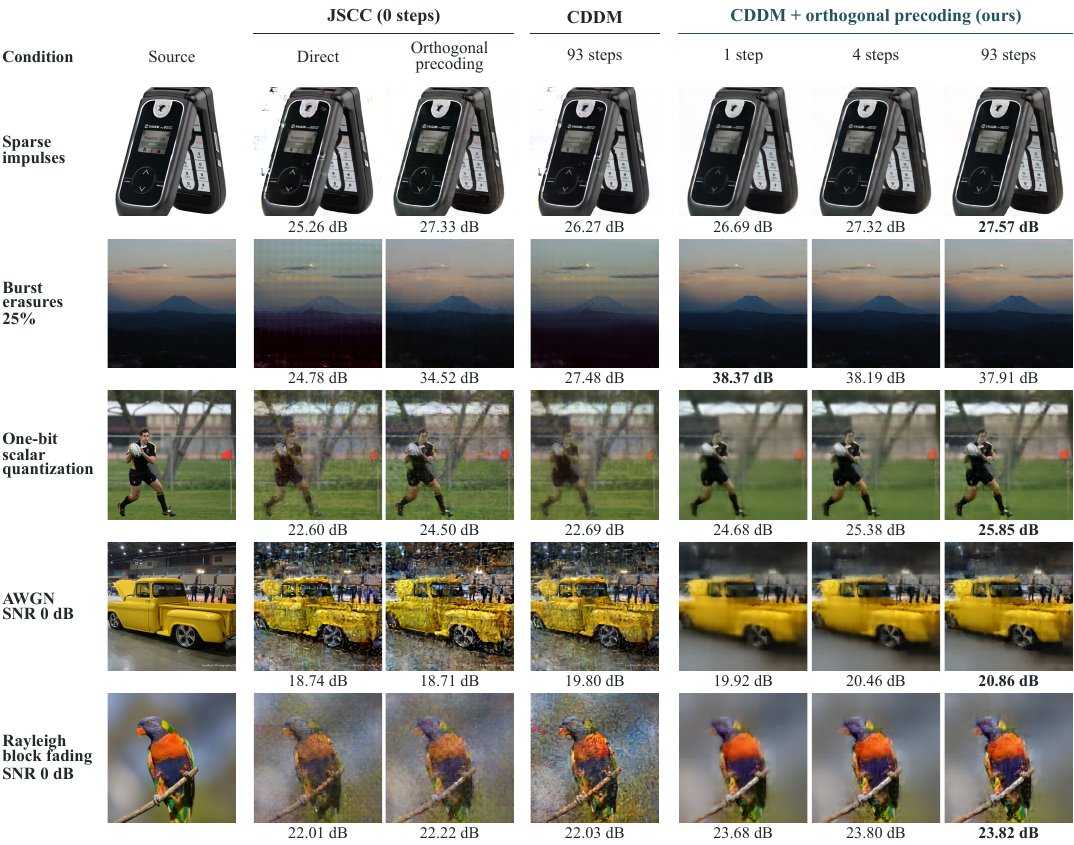}
\caption{Reconstructions from the six receivers in Table~\ref{tab:cddm-main}. Each row uses a different test image. Within a row, all six receivers share the source image and channel realization. Bold marks the highest per-image RGB PSNR in each row.}
\label{fig:cddm-fixed}
\end{figure*}

Table~\ref{tab:cddm-main} compares receivers that share the public 13~dB AWGN-trained JSCC encoder~\cite{wu2024cddm}. We use $256\times256$ validation crops from the ImageNet-200 subset of ImageNet~\cite{deng2009imagenet}, with equal weight per sampled class. Each frame uses 4608 complex slots at unit mean power, grouped into 64 packets. The receivers share the frame normalization factor as side information. Its signaling cost is excluded from all budgets. Each image in Table~\ref{tab:cddm-main} has one matched channel realization per condition. We average RGB PSNR and VGG-based LPIPS~\cite{zhang2018lpips} over images. Quantizer calibration uses disjoint training images.

The first two columns use the encoder's paired JSCC image decoder, with and without precoding. The remaining columns use the same CDDM denoiser and its paired image decoder. The baseline runs the released Gaussian or CSI-conditioned Rayleigh sampler. Our adaptation uses $H=H_{12}\otimes H_{12}\otimes H_{32}$ in each of the two real transform blocks of $U$, residual-scale matching, and the applicable final projection. Comparing budgets within these last three columns changes only the number of denoiser evaluations. Comparing JSCC with CDDM also changes the image decoder.

The AWGN and Rayleigh block-fading links use SNRs of 0 and 10~dB. On the fading link, the gain is independent across packets and constant within each packet. The impulse-only link has a 0.01 activation probability per complex slot and a 10~dB signal-to-interference ratio. The burst-erasure test uses a 25\% erased fraction. In the one-bit test, each real component supplies a sign bit delivered without error. Symmetric reconstruction levels are calibrated separately in each basis. The stated complex-slot count describes the source representation. The quantization test supplies two error-free bits per slot.

One step denotes one denoiser evaluation. With its released 10~dB SNR floor, default CDDM starts at index 92 and uses 93 evaluations across the conditions in Table~\ref{tab:cddm-main}. The adaptation uses the native SNR lookup with $-10\log_{10}(2\hat\sigma^2)$, where $\hat\sigma^2$ is the residual power per real component of the normalized frame. It initializes $X_0=v/\sqrt{1+\hat\sigma^2}$ and uses the deterministic updates in~\eqref{eq:diff-step}. All tested starts admit the three budgets in Table~\ref{tab:cddm-main}.

\emph{Precoding without diffusion.} The two zero-step JSCC receivers share their trained encoder and decoder. Adding only the transform pair increases mean PSNR by 0.75~dB under 25\% burst erasures, 1.01~dB under one-bit scalar quantization, and 0.29~dB under sparse impulses. The 10~dB AWGN scores agree to two decimal places.

\emph{Precoding at one step.} Both transmission bases use the same frozen CDDM, noise-matching rule, and final projection. Adding the precoder increases mean PSNR by 0.43~dB under burst erasures and 1.83~dB for one-bit scalar quantization. Compared with the released 93-step CDDM, the complete one-step adaptation gains 1.76 and 1.15~dB, respectively.

Among the adapted budgets, one step gives the highest mean PSNR under burst erasures (24.80~dB). Under one-bit quantization, increasing the budget from one to 93 steps raises PSNR from 22.42 to 23.28~dB and lowers LPIPS from 0.465 to 0.428. Figure~\ref{fig:cddm-fixed} shows the six receivers on a different image for each condition.

Figure~\ref{fig:cddm-snr} compares the default and adapted methods from $-10$ to 10~dB. Using the physical SNR of 0~dB to set the baseline start moves it to index 258. On AWGN, this 259-step control reaches 21.90~dB versus 21.52~dB for the four-step adaptation. Under Rayleigh block fading, the adaptation raises PSNR from 20.17 to 20.47~dB and LPIPS from 0.537 to 0.550.

\subsection{Direct and precoded transmission with frozen DiT and SiT}
\label{sec:precoding-effect}

\begin{figure*}[!p]
\centering
\includegraphics[width=\textwidth]{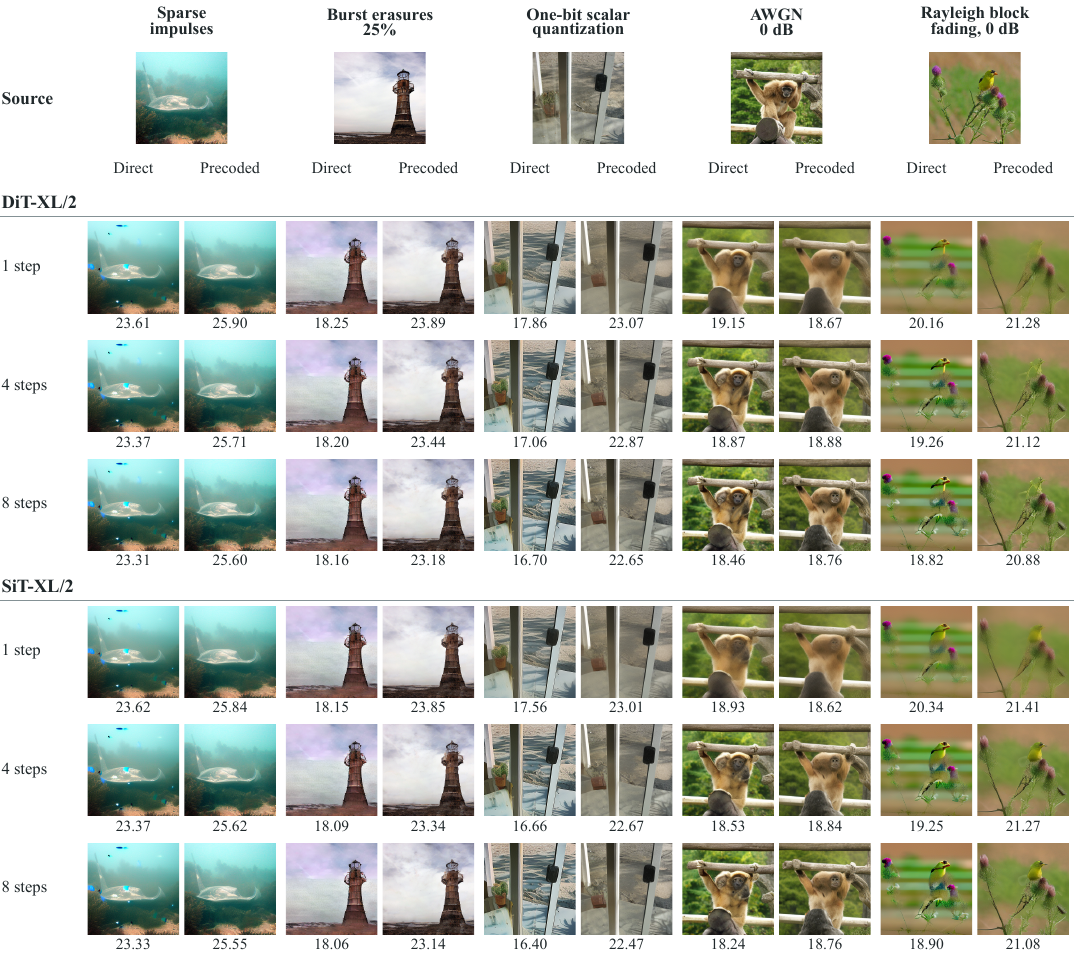}
\caption{Direct and precoded transmission with frozen DiT and SiT at one, four, and eight denoiser evaluations. Columns follow the channel conditions in Fig.~\ref{fig:cddm-fixed} using different source images. Within each column all reconstructions share the source and channel realization. AWGN and Rayleigh block fading use 0~dB. Each image pair shows direct transmission on the left and precoded transmission on the right. Numbers beneath the images are per-image RGB PSNR in dB.}
\label{fig:qual}
\end{figure*}

We scale the posterior mode of the Stable Diffusion autoencoder (MSE-finetuned) by 0.18215~\cite{rombach2022latent}. The resulting 4096 real coordinates form 2048 complex slots, arranged in 64 packets. Each frame has unit mean transmit power. We use the same validation manifest and channel parameters as in Table~\ref{tab:cddm-main}. Figure~\ref{fig:qual} uses five other images from the same manifest, one per condition in the order shown in Fig.~\ref{fig:cddm-fixed}. Each direct--precoded pair shares the channel realization. The same corrected observation and matched starting level are reused at all three budgets within each transmission basis.

DiT-XL/2 uses deterministic DDIM updates and SiT-XL/2 uses equal Euler steps toward the clean endpoint~\cite{peebles2023dit,ma2024sit}. Both models use the null class token and frozen weights. One step is one model evaluation. Erasure and quantization constraints are applied once, after the final update. Table~\ref{tab:prior-budget} averages the per-image PSNR and LPIPS over the main validation split, using one paired realization per image and condition.

\newcommand{\PriorBudgetRows}{%
Sparse impulses & Direct & \textbf{21.94} / 0.277 & 21.91 / 0.268 & 21.89 / \textbf{0.265} & \textbf{21.94} / 0.278 & 21.90 / 0.268 & 21.90 / \textbf{0.265} \\
 & Precoded & \textbf{23.15} / 0.217 & 23.01 / \textbf{0.214} & 22.92 / 0.217 & \textbf{23.10} / 0.219 & 22.94 / \textbf{0.217} & 22.87 / 0.219 \\
25\% burst erasures & Direct & \textbf{18.88} / \textbf{0.356} & 18.80 / 0.358 & 18.76 / 0.360 & \textbf{18.85} / \textbf{0.359} & 18.76 / 0.361 & 18.73 / 0.363 \\
 & Precoded & \textbf{22.29} / \textbf{0.271} & 21.93 / 0.286 & 21.75 / 0.295 & \textbf{22.22} / \textbf{0.275} & 21.80 / 0.292 & 21.65 / 0.300 \\
One-bit quantization & Direct & \textbf{17.49} / \textbf{0.437} & 16.95 / 0.440 & 16.63 / 0.447 & \textbf{17.47} / \textbf{0.442} & 16.82 / 0.447 & 16.59 / 0.452 \\
 & Precoded & \textbf{20.83} / 0.338 & 20.66 / \textbf{0.311} & 20.45 / \textbf{0.311} & \textbf{20.77} / 0.344 & 20.54 / \textbf{0.316} & 20.38 / \textbf{0.316} \\
AWGN, 0 dB & Direct & \textbf{19.88} / 0.407 & 19.74 / 0.360 & 19.48 / \textbf{0.357} & \textbf{19.80} / 0.413 & 19.60 / 0.365 & 19.40 / \textbf{0.364} \\
 & Precoded & \textbf{19.78} / 0.410 & 19.64 / 0.365 & 19.38 / \textbf{0.362} & \textbf{19.73} / 0.415 & 19.52 / 0.368 & 19.33 / \textbf{0.367} \\
Rayleigh block fading, 0 dB & Direct & \textbf{17.89} / 0.531 & 17.65 / 0.499 & 17.44 / \textbf{0.493} & \textbf{17.86} / 0.535 & 17.57 / 0.500 & 17.41 / \textbf{0.497} \\
 & Precoded & \textbf{19.20} / 0.457 & 19.05 / 0.400 & 18.76 / \textbf{0.395} & \textbf{19.15} / 0.461 & 18.93 / 0.402 & 18.70 / \textbf{0.399} \\%
}

\begin{table*}[!tp]
\caption{Denoising budget under the channels in Fig.~\ref{fig:qual}. Entries are mean PSNR (dB, higher is better) / LPIPS (lower is better). Each bold value is best across budgets within the same model and transmission basis, including ties at the displayed precision.}
\label{tab:prior-budget}
\centering\footnotesize
\setlength{\tabcolsep}{2pt}
\begin{tabular*}{\textwidth}{@{\extracolsep{\fill}}llrrrrrr@{}}
\toprule
& & \multicolumn{3}{c}{DiT-XL/2} & \multicolumn{3}{c}{SiT-XL/2} \\
\cmidrule(lr){3-5}\cmidrule(l){6-8}
Condition & Basis & 1 step & 4 steps & 8 steps & 1 step & 4 steps & 8 steps \\
\midrule
\PriorBudgetRows
\bottomrule
\end{tabular*}
\end{table*}

For both precoded models, one evaluation gives the highest mean PSNR under all five conditions. Under burst erasures, one step also minimizes LPIPS. Under one-bit quantization, four steps lower DiT's LPIPS from 0.338 to 0.311 while reducing PSNR from 20.83 to 20.66~dB. Eight steps yield the same LPIPS to the reported precision.

\emph{Native-latent ablation.} To assess how precoding behaves when frame energies vary, Table~\ref{tab:receivers} uses a fixed calibration power and one model evaluation. Both bases preserve each test frame's original energy.

\begin{table*}[!t]
\caption{One-step reconstruction with frozen DiT and SiT in native latent units}
\label{tab:receivers}
\centering
\footnotesize
\setlength{\tabcolsep}{3pt}
\begin{tabular*}{\textwidth}{@{\extracolsep{\fill}}lrrrrrr@{}}
\toprule
& \multicolumn{3}{c}{DiT-XL/2 (1 step)} & \multicolumn{3}{c}{SiT-XL/2 (1 step)} \\
\cmidrule(lr){2-4}\cmidrule(l){5-7}
Condition & No precoding & Orthogonal precoding & $\Delta$PSNR & No precoding & Orthogonal precoding & $\Delta$PSNR \\
\midrule
AWGN, 0 dB & \textbf{19.85} / \textbf{0.402} & 19.83 / 0.403 & $-0.02$ & \textbf{19.80} / 0.409 & 19.79 / \textbf{0.408} & $-0.01$ \\
Rayleigh block fading, 10 dB & 21.47 / 0.293 & \textbf{22.08} / \textbf{0.267} & $+0.61$ & 21.42 / 0.296 & \textbf{22.03} / \textbf{0.271} & $+0.61$ \\
Rayleigh block fading, $-5$ dB & 15.88 / 0.651 & \textbf{17.40} / \textbf{0.571} & $+1.52$ & 15.89 / 0.651 & \textbf{17.39} / \textbf{0.574} & $+1.50$ \\
Sparse impulses and Gaussian noise & 19.90 / 0.408 & \textbf{21.53} / \textbf{0.298} & $+1.63$ & 20.10 / 0.405 & \textbf{21.47} / \textbf{0.303} & $+1.37$ \\
25\% burst erasures & 18.72 / 0.341 & \textbf{22.42} / \textbf{0.265} & $+3.70$ & 18.70 / 0.343 & \textbf{22.36} / \textbf{0.268} & $+3.66$ \\
One-bit scalar quantization & 16.66 / 0.429 & \textbf{20.55} / \textbf{0.331} & $+3.89$ & 16.67 / 0.433 & \textbf{20.50} / \textbf{0.337} & $+3.82$ \\
Two-bit scalar quantization & 21.64 / 0.241 & \textbf{22.85} / \textbf{0.224} & $+1.20$ & 21.59 / 0.244 & \textbf{22.81} / \textbf{0.227} & $+1.23$ \\
\bottomrule
\end{tabular*}
\par\smallskip
\parbox{\textwidth}{\footnotesize Entries are mean PSNR (dB, higher is better) / LPIPS (lower is better). Bold marks the better transmission basis for each metric within each model. $\Delta$PSNR is the mean paired change from adding orthogonal precoding, in dB, computed before rounding.}
\end{table*}

The native-latent ablations use a fixed subset of the main validation split. For source crop $x_i$, let $\operatorname{PSNR}_{ibr}$ denote RGB PSNR on the unit intensity range for transmission basis $b\in\{I,HD\}$ and channel draw $r$. With $M$ scalar color samples, $R$ draws per image, and $n$ images, we report
\begin{align}
 \operatorname{PSNR}_{ibr}&=-10\log_{10}\!\left(\max\{M^{-1}\|x_i-\hat x_{ibr}\|_2^2,10^{-12}\}\right),\nonumber\\
 \Delta_i&=\frac{1}{R}\sum_{r=1}^{R}(\operatorname{PSNR}_{i,HD,r}-\operatorname{PSNR}_{i,I,r}),\nonumber\\
 \bar\Delta&=\frac{1}{n}\sum_{i=1}^n\Delta_i .
 \label{eq:paired-design}
\end{align}
We pair both bases on each draw, average within each image, then weight images equally. The native-latent tests use four draws per image for random impairments and one for deterministic quantization. Relative LPIPS reductions use the difference in means divided by the reference mean. Reported 95\% intervals are pointwise paired percentile bootstrap intervals over images (20\,000 resamples), conditional on the precoder seed.

As in the CDDM comparison, each frame has 64 blocks with independent Rayleigh gains. Here each gain applies to 64 consecutive real symbols. The SNR is $10\log_{10}(P/\nu)$ in native latent units. The burst-erasure test uses a 25\% erased fraction. The low-bit tests use the same number of levels in each basis and fit a codebook per transmitted group on the same calibration set.

Sparse impulses illustrate the interaction between the transmission basis and the receiver. Precoding alone lowers PSNR from 18.46 to 15.94~dB with the image decoder. With a single frozen DiT evaluation, the same change of basis raises PSNR from 19.90 to 21.53~dB.

On AWGN, adding precoding changes mean PSNR by at most 0.02~dB for either model (Table~\ref{tab:receivers}). For DiT, precoding reduces mean LPIPS by 22.2\% under 25\% burst erasures, 22.8\% under one-bit scalar quantization, and 26.9\% under sparse impulses on a Gaussian background. Under Rayleigh block fading at $-5$~dB the reduction is 12.3\%. SiT shows the same ordering.

Holding the precoded DiT estimate fixed isolates the final projection. Under burst erasures, restoring the retained symbols raises PSNR from 21.49 to 22.42~dB and lowers LPIPS from 0.309 to 0.265. Projection has a smaller effect on one-bit observations (20.50 to 20.55~dB and 0.336 to 0.331 LPIPS).

After averaging draws within each image, both DiT metrics improve for every image under sparse impulses, one-bit scalar quantization, and burst erasures. At two bits, 89.6\% of images improve in PSNR and 79.2\% in LPIPS.

\subsection{Gaussian fit of the residuals before and after precoding}
\label{sec:gaussianity}
\begin{figure}[!t]
\centering
\includegraphics[width=\columnwidth]{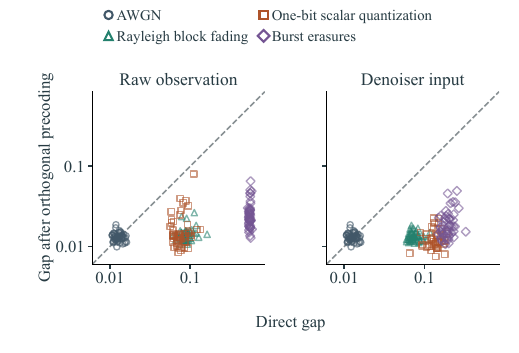}
\caption{Gaussian quantile gap for individual images, before channel correction (left) and at the denoiser input (right). The burst erasure rate is 25\%. Each marker pairs the two transmission bases for one image after averaging its channel draws. Points below the diagonal have a smaller gap after precoding. Both axes use the same logarithmic scale.}
\label{fig:marginal-pairs}
\end{figure}

\begin{figure*}[!t]
\centering
\includegraphics[width=\textwidth]{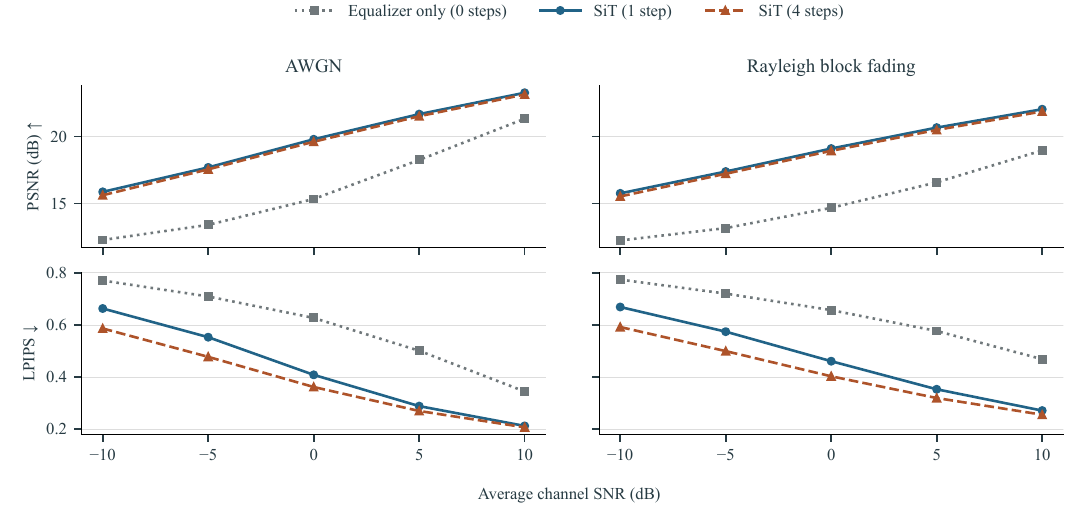}
\caption{Effect of the denoising budget under AWGN and Rayleigh block fading across five SNRs. All curves use precoding. Each point averages four paired draws within each image and then weights images equally. At zero steps, the receiver decodes the linear MMSE equalizer output. The one- and four-step receivers share the same gain-corrected observation and frozen SiT weights. Lines connect measured SNRs.}
\label{fig:budget}
\end{figure*}

\begin{figure*}[!t]
\centering
\includegraphics[width=\textwidth]{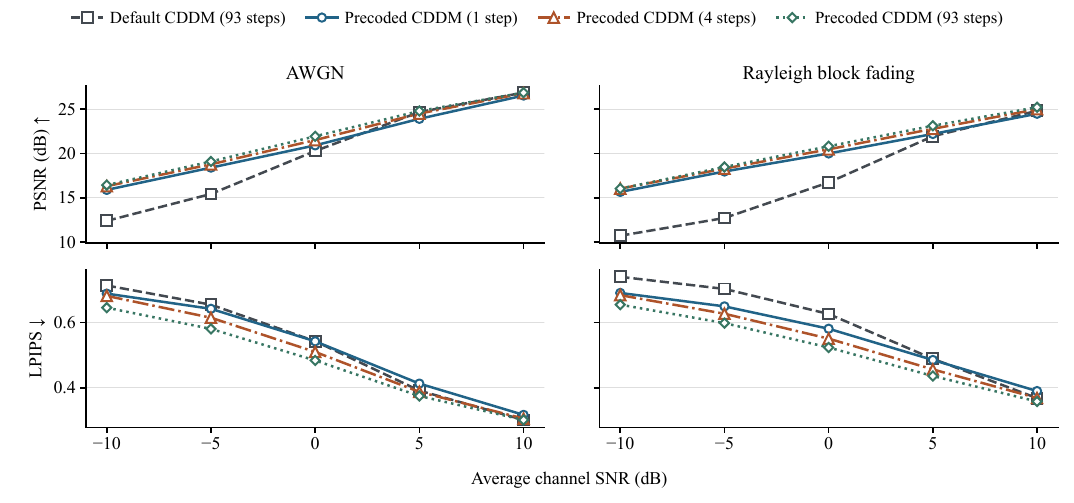}
\caption{Default CDDM (93 steps) and adapted CDDM with orthogonal precoding (1, 4, or 93 steps) on AWGN and Rayleigh block-fading channels. The methods share the frozen weights, transmit power, symbol count, and channel draw for each image. Each marker is the mean over images. Across SNRs, each image retains its standardized noise draw and, for fading, its block gains. The default sampler retains its released 10~dB floor for choosing the starting step.}
\label{fig:cddm-snr}
\end{figure*}
For each image and channel realization, we standardize its coordinate errors to zero mean and unit population variance. For sorted standardized errors $\delta^\circ_{(k)}$, we measure the mean absolute gap to the corresponding standard-normal quantiles,
\begin{equation}
  G=N^{-1}\sum_{k=1}^N |\delta^\circ_{(k)}-\Phi^{-1}((k-1/2)/N)|.
\end{equation}
Figure~\ref{fig:marginal-pairs} compares $G$ within each image, before and after the receiver's gain correction. At the actual denoiser input, precoding reduces mean $G$ from 0.0754 to 0.0134 for Rayleigh block fading, from 0.1376 to 0.0125 for one-bit scalar quantization, and from 0.1993 to 0.0201 for burst erasures. Each reduction holds for every evaluated image after averaging its channel draws. On AWGN, $G$ changes from \mbox{0.0128 to 0.0131}.

Standardizing each frame makes $G$ a measure of shape across coordinates. The smaller gap under burst erasures accompanies a 3.70~dB gain for one-step DiT (Table~\ref{tab:receivers}). White Gaussian noise already has the same law in either basis, and at 0~dB the measured DiT difference is $-0.02$~dB. Equation~\eqref{eq:be} concerns the distribution at one coordinate over repeated draws. The empirical $G$ describes the spread across coordinates within a single draw.

\subsection{Effect of the burst erasure rate}
\label{sec:interleave}
Table~\ref{tab:hd-burst} compares one-step reconstruction under 12.5\% and 25\% burst erasures. Both settings use the original transmission order and average over four burst starts per image and three precoder sign seeds. Increasing the erased fraction from 12.5\% to 25\% lowers mean PSNR by 1.09~dB for DiT and 1.12~dB for SiT.

\begin{table}[!ht]
\caption{One-step reconstruction with precoding at two burst erasure rates}
\label{tab:hd-burst}
\centering\footnotesize
\begin{tabular*}{\columnwidth}{@{\extracolsep{\fill}}lrrrr@{}}
\toprule
& \multicolumn{2}{c}{DiT-XL/2} & \multicolumn{2}{c}{SiT-XL/2} \\
\cmidrule(lr){2-3}\cmidrule(l){4-5}
Erased fraction & PSNR (dB) & LPIPS & PSNR (dB) & LPIPS \\
\midrule
12.5\% & \textbf{23.458} & \textbf{.2170} & 23.427 & .2183 \\
25\% & \textbf{22.365} & \textbf{.2660} & 22.308 & .2691 \\
\bottomrule
\end{tabular*}
\end{table}

In a separate paired comparison with the same output interleaver and 25\% burst erasures, adding Hadamard precoding increased mean PSNR by 0.63~dB for one-step DiT.

\subsection{Sparse versus dense impulses at fixed interference power}
We increase the expected number of impulses per frame from $Np=16$ to 256 while holding the Gaussian background standard deviation at 0.3 and the unconditional pulse RMS at 0.4. Both settings give $\hat\sigma=0.5$ and the same DiT starting index. For independent Bernoulli activations and Gaussian pulse amplitudes with variance $\tau^2=0.4^2/p$, the direct error has excess kurtosis
\begin{equation}
 \gamma_{2,\mathrm{dir}}=3\frac{1-p}{p}
     \left(\frac{0.4^2}{0.3^2+0.4^2}\right)^2.
 \label{eq:impulse-exp}
\end{equation}
With the same frozen DiT and one noise prediction in both bases, precoding gains 1.63~dB (95\% interval 1.40--1.89) for rare pulses and 0.41~dB (0.34--0.49) for denser impulses. Direct transmission improves from 19.90 to 21.19~dB as the pulses become denser, while precoded transmission changes from 21.53 to 21.60~dB. At fixed residual power and starting time, spreading the error helps most when the direct residual is concentrated in a few large pulses.

\subsection{Denoising steps and reconstruction quality across SNRs}
\label{sec:snr}

We sweep the SNR from $-10$ to 10~dB on AWGN and Rayleigh block-fading channels. For SiT (Fig.~\ref{fig:budget}), the one- and four-step reconstructions share the precoder, corrected observation, and starting time. The zero-step control decodes the linear MMSE estimate directly. Its comparison with one step includes both gain correction and denoising.

At $-10$~dB, one SiT step improves mean PSNR over the zero-step control by 3.58~dB under AWGN and 3.51~dB under Rayleigh block fading.

At every measured SNR on both channels, one step gives higher mean PSNR than four, while four steps give lower mean LPIPS. Under Rayleigh block fading at $-5$~dB, four steps reduce mean LPIPS by 0.075 at a PSNR cost of 0.16~dB.

Figure~\ref{fig:cddm-snr} extends the CDDM comparison in Table~\ref{tab:cddm-main} across the same SNR range. At $-10$, $-5$, and 0~dB, four adapted steps yield higher mean PSNR and lower mean LPIPS than 93 default steps on both channels. At $-10$~dB the PSNR gains are 3.92~dB on AWGN and 5.33~dB under block fading. At 10~dB, the two 93-step methods differ by less than 0.01~dB on AWGN, while the adaptation gains 0.40~dB under block fading. These comparisons include both orthogonal precoding and the change in how the denoising start is selected.

\section{Conclusion}
\label{sec:conclusion}
We found that burst erasures and low-precision quantization produce structured, signal-dependent errors in semantic representations that depart from the Gaussian perturbations used to train diffusion and flow-matching models. This observation motivated a training-free approach based on randomized Hadamard precoding. The transmitter mixes the semantic representation, and the inverse transform at the receiver spreads each localized error across its transform block. The receiver matches the estimated residual scale to the prior's schedule and enforces consistency with exact observations when available.

With precoding, the measured component-wise errors fit Gaussian marginals more closely under fading, burst erasures, and quantization. Precoding alone improved JSCC reconstruction under burst erasures and one-bit quantization, and the proposed approach supported few-step denoising with frozen CDDM, DiT, and SiT models. Under 25\% burst erasures at equal transmit power and rate, the adapted CDDM achieved 1.76~dB higher mean PSNR and 18.0\% lower mean LPIPS with one denoising step compared with the default 93-step CDDM.

\IEEEtriggeratref{33}
\bibliographystyle{IEEEtran}
\bibliography{references}
\end{document}